\documentclass[conference]{IEEEtran}
\IEEEoverridecommandlockouts
\usepackage{amsmath,amssymb,amsfonts}
\usepackage{algorithmic}
\usepackage{graphicx}
\usepackage{textcomp}
\usepackage{xcolor}
\def\BibTeX{{\rm B\kern-.05em{\sc i\kern-.025em b}\kern-.08em
    T\kern-.1667em\lower.7ex\hbox{E}\kern-.125emX}}

\usepackage{physics}
\usepackage{amsthm}

\usepackage{hyperref}
\usepackage{cleveref}

\usepackage{biblatex}
\usepackage{booktabs}

\usepackage{enumitem}

\newcommand{\pgens}[1][n]{\mathcal{G}_{#1}}
\newcommand{\C}[0]{\mathbb{C}}
\newcommand{\paulis}[1][n]{\mathcal{P}_{#1}}
\newcommand{\cv}[1]{ \left[#1\right]_{\paulis[]} }
\DeclareMathOperator{\pauliprop}{PauliProp}

\theoremstyle{definition}
\newtheorem{n-definition}{Definition}[section]
\newenvironment{definition}{\begin{n-definition}}{\end{n-definition}}

\theoremstyle{plain}
\newtheorem{n-theorem}[n-definition]{Theorem}
\newenvironment{theorem}{\begin{n-theorem}}{\end{n-theorem}}

\crefname{n-definition}{definition}{definitions}
\Crefname{n-definition}{Definition}{Definitions}

\crefname{n-theorem}{theorem}{theorems}
\Crefname{n-theorem}{Theorem}{Theorems}

\newlist{rqs}{enumerate}{1}
\setlist[rqs]{label=\textbf{RQ\arabic*:}}

\begin{document}

    \title{Beyond Exact Equivalence: Verifying Approximate Quantum Compilation with Pauli Propagation}
    
    \author{
        \IEEEauthorblockN{Matthew Tremba, Paul Hovland, Jan H\"{u}ckelheim, Ji Liu}
        \IEEEauthorblockA{
            \textit{Mathematics and Computer Science Division} \\
            \textit{Argonne National Laboratory} \\
            Lemont, USA \\  
            \thanks{Contact: ji.liu@anl.gov}
        }
    }
    
    \maketitle
    \pagestyle{plain}
\thispagestyle{plain}
    \begin{abstract}
        Trustworthy quantum computing requires verifying that compilation preserves circuit functionality within an acceptable error budget, particularly in the era of AI-proposed and implemented optimizations. Transformations such as Clifford+T synthesis introduce controlled approximations, making exact equivalence an overly restrictive verification criterion. We present a framework for verifying approximate quantum compilation using Pauli propagation. The framework computes lower and upper bounds on process infidelity from propagated Pauli-generator mismatches, accounts for truncation error, and determines whether the compiled circuit satisfies a specified tolerance. Clifford deferral, parallel propagation, and early rejection improve verification efficiency. Our evaluation shows that the framework can accept approximate transformations within tolerance and reject injected errors exceeding that tolerance. It verifies structured Hamiltonian simulation circuits with up to 128 logical qubits on a laptop, a 16$\times$ increase over the largest instance verified by the evaluated baselines. 
        We also provide two case studies demonstrating the framework's utility for verification-guided FTQC synthesis optimization and for verifying AI-optimized quantum circuits.
    \end{abstract}
    
    
    \section{Introduction}

To execute a program on a quantum computer, a compiler must first translate the program from source code to executable code, both typically in the form of a quantum circuit~\cite{nielsen_2010_quantum, yan_2025_quantum}.
Since the compiler may introduce errors, it is important to check that the source and compiled circuits maintain equivalent functionality; this is the problem of \emph{quantum circuit equivalence checking} (QCEC)~\cite{burgholzer_2021_advanced, burgholzer_2020_power, peham_2022_equivalence, mei_2024_equivalence, thanos_2023_fast, yu_2025_scalable}. 
Compilers in both the noisy intermediate-scale quantum (NISQ)~\cite{preskill_2018_quantum} and fault-tolerant quantum computing (FTQC)~\cite{gottesman_2009_introduction} paradigms typically proceed as a series of passes, each of which can be independently verified using QCEC tools.
Two common passes are \emph{synthesis}~\cite{ross_2016_optimal, paradis_2024_synthetiq, patel_2022_quest, liu_2023_tackling}, in which the compiler rewrites the circuit in the universal gate set supported by the target hardware, and \emph{optimization}~\cite{li_2019_tackling, yan_2025_quantum}, in which the compiler optimizes the circuit's various resources like gate count, runtime, and noise sensitivity. Modern quantum compilers exploit high-level Pauli structure~\cite{li2022paulihedral, machiya2026monteq}, rewriting and resynthesis~\cite{xu2025optimizing, liu_2023_tackling}, phase-polynomial optimization~\cite{li2025hopps, chen2026leveraging}, and superoptimization~\cite{xu2022quartz}.
These sophisticated transformations motivate independent
verification of compiled circuits.
In both synthesis and optimization, changes to the circuit may be \emph{exact}, in which the compiled circuit's gates have identical functionality to the gates they replace, or \emph{approximate}, in which the compiled circuit's gates are within some distance \( \varepsilon \) of the gates they replace.
A particularly important example of approximate synthesis is compilation to the Clifford+T gateset \( \{CX, H, S, T\} \), which is one of the most widely-targeted gatesets for near-term FTQC~\cite{ross_2016_optimal}. Such approximations introduce a fundamental challenge
for QCEC: distinguishing acceptable approximation
errors from unintended compiler errors.
The increasing use of AI for quantum circuit synthesis
and optimization further motivates efficient
QCEC~\cite{shirobokov_2026_discovering,
ugale_2026_q3satgpt,weiden_2025_making,yan_2025_quantum}.
AI-driven methods can generate numerous candidate
circuits without guaranteed correctness, making
independent verification essential. Moreover,
verification must be sufficiently fast to avoid
becoming a bottleneck in iterative optimization.

\begin{figure*}[t]
    \includegraphics[width=\linewidth]{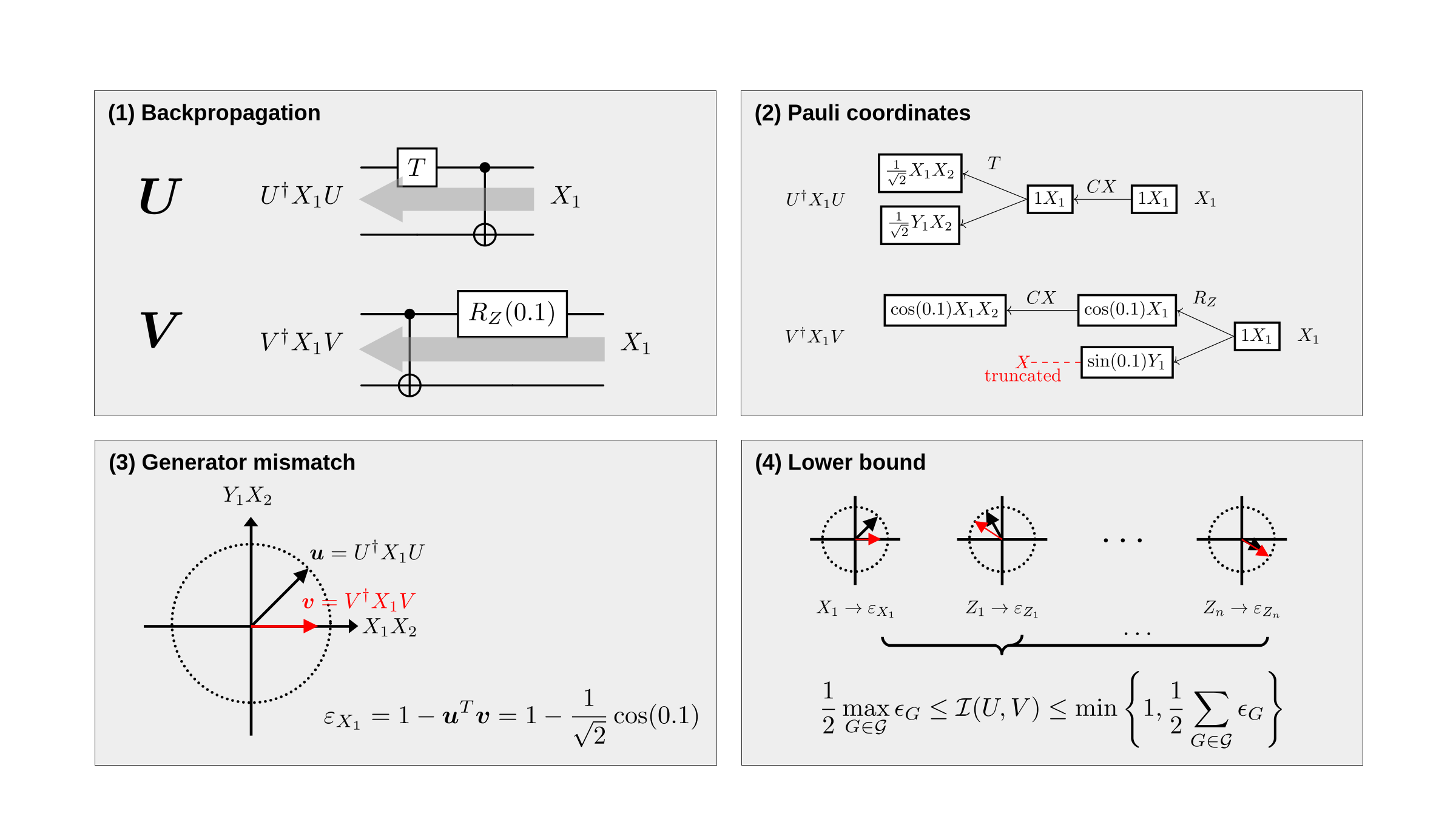}
    \caption{
        An overview of PauliVerify.
        (1) Given $n$-qubit circuits $U$ and $V$, the algorithm first backpropagates the Pauli generators \( \pgens = \{X_i, Z_i\}_{i=1}^n \).
        (2) Each gate evolves the generator's Pauli coordinates.
        Clifford gates maintain the number of non-zero coordinates, while non-Clifford gates cause branching.
        (3) After propagation, the mismatch \( \varepsilon_G \) between $U$ and $V$'s vectors of Pauli coordinates is quantified via an inner product.
        (4) The individual \( \varepsilon_G \) are combined into upper and lower bounds on the process infidelity \( \mathcal{I}(U, V) \).
    }
    \label{fig:overview}
\end{figure*}

This paper focuses on approximate quantum circuit equivalence checking, particularly for Clifford+T synthesis and AI-driven optimizations. Existing QCEC methods primarily target exact equivalence. Decision-diagram-based approaches exploit circuit reversibility and gate cancellation to efficiently verify structurally similar circuits~\cite{burgholzer_2021_advanced}, while ZX-calculus-based methods use graph rewriting and simplification. However, these methods generally cannot certify approximate equivalence within a specified error tolerance, often reporting approximately equivalent circuits as inequivalent or inconclusive.

In this paper, we present \emph{PauliVerify}, a scalable framework for approximate quantum circuit equivalence
checking based on Pauli propagation. The overview of PauliVerify is shown in Figure~\ref{fig:overview}. Our approach exploits the property that two $n$-qubit unitaries are equivalent up to global phase if and only if
they transform the $2n$ Pauli generators identically.
For example, Clifford circuits map each Pauli
generator to a single signed Pauli string, allowing
equivalence to be checked by comparing their
generator mappings~\cite{thanos_2023_fast}. For general circuits,
non-Clifford gates may expand each generator into
a linear combination of Pauli strings. PauliVerify
leverages existing Pauli propagation simulators to
compute and compare these generator images without
constructing the full matrices. We
independently derive lower and upper bounds on
process infidelity from generator mismatches and
extend them to account for truncation errors.

PauliVerify builds on existing Pauli propagation
simulators through a modular backend interface.
To support approximate propagation, we track
discarded Pauli coefficients and incorporate
their accumulated errors into the process-infidelity
bounds. The independent generator comparisons
also make most of the verification workload
naturally parallelizable (see \cref{ssec:parallel_execution}). We further introduce
optimizations, including Clifford deferral,
generator selection, and early rejection,
to improve verification efficiency.

Our evaluation demonstrates that PauliVerify can
distinguish expected synthesis approximation errors
from compiler errors using an appropriate tolerance. The continuous output of PauliVerify provides more information on circuit similarity than the categorical equal/not equal output of traditional checkers.
By exploiting sparse Pauli representations,
PauliVerify also scales to structured FTQC circuits
with over 100 logical qubits on a laptop,
without explicitly constructing their unitary matrices.

Our work makes the following contributions:
\begin{enumerate}
    \item We present PauliVerify, a scalable, parallel verification framework for approximate QCEC based on Pauli propagation. We develop optimization methods including Clifford deferral, generator
    selection, and early rejection.

    \item We establish process-infidelity bounds
    from generator mismatches and extend them to
    account for errors introduced by truncated
    Pauli propagation.

    \item We demonstrate PauliVerify's sacalability by distinguishing acceptable approximation errors from compiler errors and verify structured circuits up to 128 qubits, 16$\times$ larger than those supported by the next-closest tool.
    
    \item We present two case studies demonstrating how PauliVerify enables verification-guided fault-tolerant circuit synthesis and validates AI-driven circuit optimizations.
\end{enumerate}

    \section{Background and Related Works}

\subsection{Quantum Computing}

The data of a quantum computation is a \emph{state}, which is physically encoded in the hardware by a series of two-level quantum systems called \emph{qubits}.
Each qubit has two basis states \( \ket{0} \) and \( \ket{1} \), and the qubit's overall state can be mathematically represented by a \emph{state vector} \( \ket{\psi} = \alpha_0 \ket{0} + \alpha_1 \ket{1} \in \C^2 \) such that \( |\alpha_0|^2 + |\alpha_1|^2 = 1 \).
Generalizing, the state vector of an $n$-qubit system is a unit vector \( \ket{\psi} \in \C^{2^n} \), with basis vectors \( \{ \ket{b} = \bigotimes_{j=1}^n v \, | \, v \in \ket{0}, \ket{1} \} \).

A \emph{quantum circuit} specifies a quantum computation using wires to represent qubits and gates to represent elementary operations applied to those qubits.
Mathematically, a quantum circuit can be identified with a \emph{unitary matrix} \( U \in \C^{2^n \times 2^n} \), which transforms the input state vector \( \ket{\psi} \) to the state \( U \ket{\psi} \).
We can compute a full circuit's unitary from the unitaries of its constituent gates, using the Kronecker tensor product for parallel gates and matrix-matrix products for sequential ones.

Once the computation finishes, the output state \( U \ket{\psi} \) is measured against some observable $O$ and observed to in some basis state \( \ket{b} \), with the probability of observing a particular state given by the \emph{Born rule}~\cite{nielsen_2010_quantum}.
Mathematically, $O$ is represented by a \emph{Hermitian matrix}, \( \ket{b} \) is an eigenvector of $O$, and the probability of measuring \( \ket{b} \) is given by \( P(b) = | \bra{b} U \ket{\psi} |^2 \).
Repeated executions, or \emph{shots}, estimate the output probability distribution in the chosen measurement basis.

By the Born rule, quantum circuits that differ only by a global
phase, i.e., $V = e^{i\theta}U$, are physically indistinguishable.
In this work, we consider the equivalence of two unitaries $U$
and $V$ up to a global phase, denoted by $U \simeq V$. For the circuits that are approximately equivalent,
measuring the accuracy of a circuit's approximation requires us to choose a measure of circuit similarity. Let $U$ and $V$ be $n$-qubit unitary circuits, with $d=2^n$. We measure their discrepancy using the
process infidelity~\cite{gilchrist2005distance}
\begin{equation}
    \mathcal I(U,V)
    =1-\frac{|\operatorname{Tr}(U^\dagger V)|^2}{d^2},
    \label{eq:pf-process-infidelity}
\end{equation}
which lies in $[0,1]$ and $\mathcal I(U,V) = 0$ precisely when
$U$ and $V$ are equivalent up to global phase.

\subsection{Pauli Matrices}

Pauli matrices form the mathematical basis of our approach. We briefly introduce their definitions and relevant properties.

\begin{definition}
    The \emph{$n$-qubit Pauli matrices} are the set \( \paulis = \{ \sigma_1 \otimes \cdots \otimes \sigma_n \; | \; \sigma_i \in \{ I, X, Y, Z \} \} \), where
    \begin{equation*}
        I = \begin{matrix} 1 & 0 \\ 0 & 1 \end{matrix}, \quad
        X = \begin{matrix} 0 & 1 \\ 1 & 0 \end{matrix}, \quad 
        Y = \begin{matrix} 0 & -i \\ i & 0 \end{matrix}, \quad \text{and} \;
        Z = \begin{matrix} 1 & 0 \\ 0 & -1 \end{matrix}.
    \end{equation*}
\end{definition}

The Pauli matrices have several important properties~\cite{aaronson_2004_improved, mei_2024_equivalence, nielsen_2010_quantum}, among which we emphasize two.
First, the Paulis form a basis for \( \C^{2^n \times 2^n} \).
Accordingly, any $M$ can be written as a linear combination of Paulis, and we compactly express the coefficients of such a linear combination as the \emph{Pauli coordinate vector} (PCV), denoted \( \cv{M} \).
Second, the Paulis are generated by the $2n$ \emph{Pauli generators} \( \mathcal{G} = \{ X_i, Z_i \}_{i=1}^n \).

\subsection{Pauli Propagation and Equivalence Checking}

\paragraph{Pauli Propagation}
Let $C$ be a quantum circuit with corresponding unitary $U$, and $O$ be an observable.
Then \emph{Pauli propagation} is the function
\begin{equation*}
    \pauliprop(C, O) = \cv{U^\dag O U}.
\end{equation*}

Pauli propagation simulates quantum computation in the Heisenberg picture, in which the observable $O$ is evolved in reverse to \( U^\dag O U \) and measured on the input state.
Rather than returning \( U^\dag O U \) as a matrix, Pauli propagation returns the unique PCV corresponding to it. The main idea of Pauli propagation is illustrated in \cref{fig:overview}(2). When the Pauli operator propagates through a non-Clifford Pauli product rotation, it may branch into two Pauli operators. When it propagates through a Clifford operation, it remains a single branch. While the number of Paulis grows exponentially with the number of non-Clifford rotations in general, many of the Paulis have very small coefficients. To enable the efficient calculation, Pauli propagation packages often introduce a truncation threshold for truncating the terms with small coefficients.

Multiple software packages implement Pauli propagation for the purposes of simulation, circuit optimization, etc.~\cite{bayraktar_2023_cuquantum, fuller_2025_improved, rudolph_2026_pauli}.
Typically, these packages perform propagation as a gate-by-gate evolution applied to the initial observable's PCV.
The computation begins with an observable $O$, then applies circuit operations from back to front.
Each operation updates the PCV locally on the operation's corresponding qubits.
Typically, these operations consist of individual gates or layers of simultaneous gates, along with a corresponding rule for updating the vector's weights.

\paragraph{Equivalence Checking}
Quantum circuit equivalence can be verified using the following theorem established by~\cite{thanos_2023_fast}.

\begin{theorem}
    \label{thm:eq_by_generator}
    Let $C_1$ and $C_2$ be two $n$-qubit quantum circuits with corresponding unitaries $U$ and $V$, respectively.
    Then \( U \simeq V \) if and only if, for all generators \( G \in \pgens \), we have \( U G U^\dag = V G V^\dag \).
\end{theorem}

The algorithm works as follows.
For every \( G \in \pgens \), propagate $G$ through $C_1$ and $C_2$ to obtain \( \cv{U^\dag G U} \) and \( \cv{V^\dag G V} \).
Since the Paulis form a basis, \( U^\dag G U = V^\dag G V \) if and only if \( \cv{U^\dag G U} = \cv{V^\dag G V} \).
Moreover, \( U^\dag G U = U^\dag G (U^\dag)^\dag \).
So, for each $G$, check the equivalence of these two vectors.
If they are equal for every $G$, then \( U^\dag \simeq V^\dag \) by \cref{thm:eq_by_generator}; otherwise, they are not.
Then since \( U^\dag \simeq V^\dag \iff U \simeq V \), the same output is precisely the functional equivalence of circuits $C_1$ and $C_2$.
For an example of this algorithm in practice, see Example 3 from~\cite{mei_2024_equivalence}.

\subsection{Related Work}

Efforts to improve the efficiency of quantum circuit equivalence checking have spawned a variety of techniques, including decision diagrams~\cite{burgholzer_2020_verifying, burgholzer_2020_improved, burgholzer_2021_advanced, burgholzer_2021_hybrid, wille_2022_tools}, ZX-calculus~\cite{vandewetering_2020_zx, peham_2022_equivalence}, Pauli propagation~\cite{thanos_2023_fast, mei_2024_equivalence}, and simulation~\cite{burgholzer_2020_power, burgholzer_2021_random}.

The current state-of-the-art approach, alternating decision diagrams, constructs a complex-weighted decision diagram representing \( U^\dag V \) by alternately applying gates from their respective circuits~\cite{burgholzer_2021_advanced}.
Since \( U \simeq V \) if and only if \( U^\dag V \simeq I \), the two circuits are declared equal if the final decision diagram is within some tolerance of the decision diagram for identity $I$.
This method takes advantage of the reversibility and structure of quantum circuits; reversibility allows the inverse circuit \( U^\dag \) to be constructed trivially, while the structure helps alternating gate applications cancel one another and thus keep the intermediate decision diagram representation small.
So, while the decision diagram can grow exponentially in the worst case, it remains efficient for many practical applications. Meanwhile, ZX-calculus checkers simplify both circuits' graphical ZX-diagrams and compares them~\cite{peham_2022_equivalence}.
State simulation simulates a few randomly chosen candidate states using any available simulation backend, and compares the output states~\cite{burgholzer_2020_power}.

Each approach differs in the kind of verification it can provide.
For example, the ZX-calculus rewriting rules used by~\cite{peham_2022_equivalence} admit no canonical form.
So, the checker can \emph{accept equivalence} when equivalent ZX-diagrams are found, but cannot \emph{reject equivalence} when no equivalent ZX-diagrams are found.  

Approximate QCEC has also been investigated,
primarily in the context of noisy quantum circuits.
Hong et al.~\cite{hong2021approximate} propose
tensor-network based algorithms to compute the
Jamiolkowski fidelity between ideal circuits and
their noisy implementations, capturing deviations
introduced by quantum noise channels.
Huang et al.~\cite{huang2025approximation} further
explore tensor-network-based equivalence checking
using singular value decomposition to
approximate noise effects and improve scalability.

QCEC tools targeting specific circuit classes have also been investigated.
For example,~\cite{thanos_2023_fast} uses \cref{thm:eq_by_generator} and the algorithm defined in Section 2.3 to efficiently check the equivalence of Clifford circuits using Pauli propagation.
Since any Clifford $C$ satisfies \( C^\dag P C \in \paulis \), the observable evolved by Pauli propagation has a single non-zero Pauli at each step, i.e. no branching in the weights.
Consequently, each of $2n$ generators in \( \pgens \) can be propagated extremely efficiently, and the equality of Clifford circuits can be checked very quickly.
Other circuit classes amenable to dedicated checkers are shallow circuits~\cite{yu_2025_scalable}, variational quantum algorithms~\cite{peham_2023_equivalence}, and cyclic quantum walks~\cite{campbell_2024_formal}.

Pauli propagation has also previously been used for general equivalence checking, in combination with weighted model counting~\cite{mei_2024_equivalence}.
Essentially, this method encodes the Pauli coordinates evolved during Pauli propagation as Boolean formulas and weights for particular assignments of Boolean variables.
Then, the open-source ECMC tool counts the Boolean assignments satisfying the formulas and computes a weighted sum; if the total sum is 1 for each generator in \( \pgens \), then \( U \simeq V \).
Reducing the circuit equivalence problem to weighted model counting facilitates the use of mature model counting tools like ECMC, which allows somewhat greater scalability. Independently and concurrently, Xia et al.~\cite{xia2026structure} developed a sparse-Pauli equivalence checker combining generator-based bounds equivalent to ours with cut-miter verification.

Formal verification has also been applied to QCEC~\cite{lewis_2023_formal, govindankutty_2026_review, campbell_2024_formal}. For example,~\cite{sato_2026_formal} uses formal logic in Maude to verify quantum arithmetic circuits, a key building block used across a variety of important quantum algorithms.

Finally, one alternative to checking circuit equivalence directly is to instead to check correctness of the compiler itself.
For example, CertiQ~\cite{shi_2020_certiq} and Giallar~\cite{tao_2022_giallar} provide automatic verification of quantum compiler passes, and have demonstrated the correctness of many passes in the Qiskit compiler.
Others have created compiler frameworks that enforce correctness from the ground up, such as the Verified Optimizer for Quantum Circuits~\cite{hietala_2021_verified} written using the Coq proof assistant.

    \section{Motivation}

As quantum computing advances, quantum circuit equivalence checking (QCEC) faces three emerging challenges: supporting approximate transformations, scaling to larger circuits, and enabling fast and approximate verification for AI-driven optimization.

\emph{Approximate equivalence.}
Approximation is common in quantum compilation, particularly for fault-tolerant quantum computing (FTQC). Errors can arise from algorithmic approximations, such as Trotterization~\cite{childs2019theory}, and gate synthesis, such as decomposing arbitrary rotations into Clifford+$T$ gates. As we will demonstrate in \cref{subsec:RQ1}, exact equivalence checkers may incorrectly reject valid approximate transformations. More importantly, a practical verifier must distinguish acceptable approximation errors from unintended errors caused by compiler bugs.

\emph{Scalability.}
As quantum systems scale to hundreds of qubits and beyond, verifying increasingly large and complex circuits becomes challenging. Although existing QCEC tools can efficiently verify certain circuit classes, their performance may degrade significantly for larger circuits with complex non-Clifford structures. This creates a growing need for scalable verification methods that can support practical quantum compilation workflows.

\emph{Fast and approximate verification for AI-driven optimization.}
The increasing adoption of AI for quantum circuit synthesis and optimization further raises the demand for efficient QCEC~\cite{shirobokov_2026_discovering, ugale_2026_q3satgpt, weiden_2025_making, yan_2025_quantum}.
AI-driven methods can generate large numbers of candidate circuits without guaranteed correctness, making independent verification essential.
Moreover, verification must be sufficiently fast to avoid becoming a bottleneck in iterative optimization.
Existing fast verifiers, such as Google's Kickmix software package~\cite{khattar2026leveraging}, exploit restricted circuit structures (e.g., classically reversible circuits) but cannot directly handle general quantum circuits, motivating the need for a fast, general-purpose verifier.
Furthermore, AI-driven optimization may introduce approximate transformations, reinforcing the need for efficient approximate equivalence checking.

Together, these challenges motivate the development of QCEC methods that (1) support approximate equivalence with explicit error bounds, (2) scale to large and complex circuits, and (3) provide fast verification for AI-driven quantum compilation.

 \emph{Our approach.}
Pauli propagation provides a promising foundation for addressing these challenges. It efficiently simulates certain structured quantum circuits using sparse Pauli representations, avoiding the exponential memory cost of explicitly constructing unitary matrices. Moreover, exact circuit equivalence can be characterized by comparing the propagated images of only $2n$ Pauli generators for $n$-qubit circuits.

Building on these properties, we develop \emph{PauliVerify} to address three key challenges: \emph{(1) approximate equivalence}, by deriving circuit-level process-infidelity bounds from individual generator mismatches; \emph{(2) scalable verification}, by incorporating truncation-error bounds and optimizing Pauli propagation through Clifford deferral; and \emph{(3) fast verification for AI-driven optimization}, by exploiting parallel generator comparisons and early rejection to efficiently evaluate AI-generated candidate circuits. We present the theoretical foundation in
\cref{sec:pf-error-bounds} and the framework design in \cref{sec:framework}.

    \section{Error Bounds Analysis}
\label{sec:pf-error-bounds}

Our checker compares two circuits through their action on Pauli generators without explicitly constructing their unitary matrices.
Two key challenges remain: (1) how to translate the overlaps between propagated Pauli generators into a global bound on circuit error, and (2) how to maintain a rigorous error bound when Pauli propagation introduces truncation errors. In this section, we address both challenges by deriving circuit-level error bounds for exact and truncated Pauli propagation.

\subsection{From Generator Mismatch to a Global Error Bound}
\label{sec:pf-generator-comparisons}

Let $U$ and $V$ be $n$-qubit unitary circuits, with
$d=2^n$. We measure their discrepancy in Eq.~\ref{eq:pf-process-infidelity}.

Exact equivalence can be characterized by agreement
on the propagated images of the $2n$ Pauli generators
$\mathcal G=\{X_i,Z_i\}_{i=1}^n$
\cite{thanos_2023_fast, mei_2024_equivalence}.
We adopt Heisenberg-picture propagation, which evolves observables backward from the end of a circuit to its beginning,
as commonly used in Pauli propagation methods. For each $G\in\mathcal G$, we compute the real
Pauli coefficient vectors $a_G$ and $b_G$
representing $U^\dagger G U$ and $V^\dagger G V$,
respectively. These vectors can be obtained using
existing Pauli propagation packages.

Rather than constructing the circuit unitaries,
PauliVerify compares their actions through
Pauli propagation. For each generator
$G\in\mathcal G$, we compute the corresponding
coefficient vectors $a_G$ and $b_G$ for
circuits $U$ and $V$, respectively.

By Pauli orthogonality,
$\|a_G\|_2=\|b_G\|_2=1$.
We define the \emph{generator mismatch} as
\begin{equation}
    \begin{aligned}
    \epsilon_G
    &:=\frac12\|a_G-b_G\|_2^2
    =1-a_G^{\mathsf T}b_G\\
    &=1-\frac1d
    \operatorname{Tr}(U^\dagger G U V^\dagger G V).
    \end{aligned}
    \label{eq:pf-generator-mismatch}
\end{equation}
Here, $\epsilon_G\in[0,2]$ quantifies the
discrepancy between the two propagated images.
We first assume exact Pauli propagation and
establish a global bound from these individual
mismatches.

\begin{theorem}[Process-infidelity bound]
\label{thm:pf-process-bound}
The process infidelity of two $n$-qubit unitaries
$U,V$ satisfies
\begin{equation}
    \boxed{
    \frac12\max_{G\in\mathcal G}\epsilon_G
    \leq \mathcal I(U,V)
    \leq
    \min\left\{1,\frac12
    \sum_{G\in\mathcal G}\epsilon_G\right\}.
    }
    \label{eq:pf-exact-interval}
\end{equation}
\end{theorem}

\begin{proof}
Let $W=UV^\dagger$ and expand it in the Pauli
basis $\mathcal P_n=\{I,X,Y,Z\}^{\otimes n}$:
\begin{equation}
    W=\sum_{P\in\mathcal P_n}\alpha_P P,
    \qquad
    \alpha_P=\frac1d\operatorname{Tr}(PW).
\end{equation}
Since $W$ is unitary, Pauli orthogonality gives
$\sum_P|\alpha_P|^2=1$.
Noting that $\alpha_I=\operatorname{Tr}(W)/d$,
we obtain
\begin{equation}
    \mathcal I(U,V)
    = 1-\frac{|\operatorname{Tr}(W)|^2}{d^2}
    =1-|\alpha_I|^2
    =\sum_{P\neq I}|\alpha_P|^2.
    \label{eq:pauli_process_infidelity}
\end{equation}

For each generator $G$, unitary invariance of
the Frobenius norm gives
\begin{equation}
    \epsilon_G
    =\frac1{2d}
    \|U^\dagger G U-V^\dagger G V\|_F^2
    =\frac1{2d}\|[G,W]\|_F^2.
    \label{eq:pf-commutator-mismatch}
\end{equation}
Since Pauli operators either commute or
anticommute, expanding $W$ and applying
Pauli orthogonality yields
\begin{equation}
    \boxed{
    \frac{\epsilon_G}{2}
    =\sum_{\substack{P\in\mathcal P_n\\GP=-PG}}
    |\alpha_P|^2.
    }
    \label{eq:generator_anticommutation}
\end{equation}
Equation~\ref{eq:generator_anticommutation} highlights that generator mismatches equal to the sum of anticommuting Pauli coefficient weights. The detailed derivations of Eqs.~\eqref{eq:pf-commutator-mismatch} and~\eqref{eq:generator_anticommutation} are provided in Appendix~\ref{app:pf-pauli-identities}.

Every Pauli string that anticommutes with $G$
is nonidentity. Therefore,
Eqs.~\eqref{eq:pauli_process_infidelity}
and~\eqref{eq:generator_anticommutation} give
\begin{equation}
    \frac{\epsilon_G}{2}
    \leq\sum_{P\neq I}|\alpha_P|^2
    =\mathcal I(U,V),
\end{equation}
establishing the lower bound.

For the upper bound, summing
Eq.~\eqref{eq:generator_anticommutation}
over all generators gives
\begin{equation}
    \frac12\sum_{G\in\mathcal G}\epsilon_G
    =\sum_{P\neq I}k(P)|\alpha_P|^2,
    \label{eq:anticommutation_count}
\end{equation}
where
$k(P)=|\{G\in\mathcal G:GP=-PG\}|$
counts the generators that anticommute with $P$. Importantly, the coefficients $\alpha_P$ belong
to the fixed relative unitary $W=UV^\dagger$
and are independent of $G$.

Every nonidentity Pauli string has at least one
nonidentity local factor, which anticommutes
with either $X_i$ or $Z_i$. Thus,
$k(P)\geq1$ for all $P\neq I$, implying
\begin{equation}
    \frac12\sum_{G\in\mathcal G}\epsilon_G
    \geq\sum_{P\neq I}|\alpha_P|^2
    =\mathcal I(U,V).
\end{equation}
Together with $\mathcal I(U,V)\leq1$,
this completes the proof.
\end{proof}

In practice, Pauli propagation may discard small
coefficients to reduce computational cost.
Section~\ref{sec:pf-truncated-bound} extends
Theorem~\ref{thm:pf-process-bound} to account
for the resulting truncation errors.

\subsection{Accounting for Truncation Errors}
\label{sec:pf-truncated-bound}

The preceding bound assumes exact Pauli propagation.
In practice, Pauli propagation packages often discard
terms with small coefficients to reduce computational
cost. Consequently, the computed coefficient vectors
may differ from the exact vectors $a_G$ and $b_G$.
Directly substituting these approximate vectors into
Eq.~\eqref{eq:pf-generator-mismatch} may underestimate
the generator mismatch and invalidate the global bound.
We therefore account for truncation errors at both
the generator and circuit levels.

\emph{Bounding propagation errors.}
Let $\widehat a_G$ and $\widehat b_G$ denote the
coefficient vectors obtained through truncated
propagation. We seek bounds
\begin{equation}
    \|a_G-\widehat a_G\|_2\leq\delta_{U,G},
    \qquad
    \|b_G-\widehat b_G\|_2\leq\delta_{V,G}.
    \label{eq:pf-truncation-errors}
\end{equation}

These bounds $\delta_{U,G}$ and $\delta_{V,G}$ can be computed by tracking the Pauli
coefficients discarded during propagation.
For either circuit $C\in\{U,V\}$ and generator $G$,
let $D_k$ denote the set of Pauli terms discarded at propagation step $k$. If $c_{P,k}$ is the coefficient of
term $P$ immediately before deletion, the error introduced at that step has norm
\begin{equation}
    s_{C,G,k}
    =\left(\sum_{P\in D_k}|c_{P,k}|^2\right)^{1/2}.
    \label{eq:pf-step-truncation}
\end{equation}

Because unitary Pauli propagation preserves
coefficient-vector distances, the error accumulated
before a step is unchanged by the next exact gate
update. Deleting coefficients introduces an additional
error of norm $s_{C,G,k}$. By the triangle inequality,
the total propagation error is therefore bounded by
\begin{equation}
    \boxed{
    \delta_{C,G}=\sum_k s_{C,G,k}.
    }
    \label{eq:pf-truncation-budget}
\end{equation}
This bound requires only the discarded coefficients
and can be computed during truncated propagation,
without constructing the exact coefficient vectors.

\emph{Bounding generator mismatches.}
We next use these propagation error bounds to
bound the exact generator mismatch $\epsilon_G$.
Recall from Eq.~\eqref{eq:pf-generator-mismatch} that
$\epsilon_G=\frac12\|a_G-b_G\|_2^2$.
Define
\begin{equation}
    \widehat d_G
    =\|\widehat a_G-\widehat b_G\|_2,
    \qquad
    \Delta_G=\delta_{U,G}+\delta_{V,G}.
\end{equation}
Applying the triangle inequality gives
\begin{equation}
    \max\{0,\widehat d_G-\Delta_G\}
    \leq \|a_G-b_G\|_2
    \leq \widehat d_G+\Delta_G.
\end{equation}
Since $\epsilon_G=\frac12\|a_G-b_G\|_2^2$
and $\epsilon_G\leq2$, we obtain
\begin{equation}
    \begin{aligned}
    \ell_G
    &=\frac12\max\{0,\widehat d_G-\Delta_G\}^2,\\
    u_G
    &=\min\left\{2,\frac12
      (\widehat d_G+\Delta_G)^2\right\},
    \end{aligned}
    \label{eq:pf-mismatch-interval}
\end{equation}
such that $\ell_G\leq\epsilon_G\leq u_G$.

\emph{Bounding circuit error.}
Finally, substituting these generator mismatch bounds
into Theorem~\ref{thm:pf-process-bound} gives
\begin{equation}
    \boxed{
    \frac12\max_{G\in\mathcal G}\ell_G
    \leq \mathcal I(U,V)
    \leq \min\left\{1,\frac12
    \sum_{G\in\mathcal G}u_G\right\}.
    }
    \label{eq:pf-truncated-interval}
\end{equation}
This extends the exact-propagation bound to
truncated Pauli propagation. When no terms are
discarded, $\delta_{U,G}=\delta_{V,G}=0$,
and Eq.~\eqref{eq:pf-truncated-interval}
reduces to Eq.~\eqref{eq:pf-exact-interval}.

Given a process-infidelity tolerance $\eta$, which can be specified by the user or determined empirically as discussed in Section~\ref{subsec:RQ1}, the checker \emph{accepts equivalence} if the upper bound does not exceed $\eta$, \emph{rejects equivalence} if the lower bound exceeds $\eta$, and otherwise returns \emph{inconclusive}.
    
    \begin{figure*}[t]
    \includegraphics[width=\linewidth]{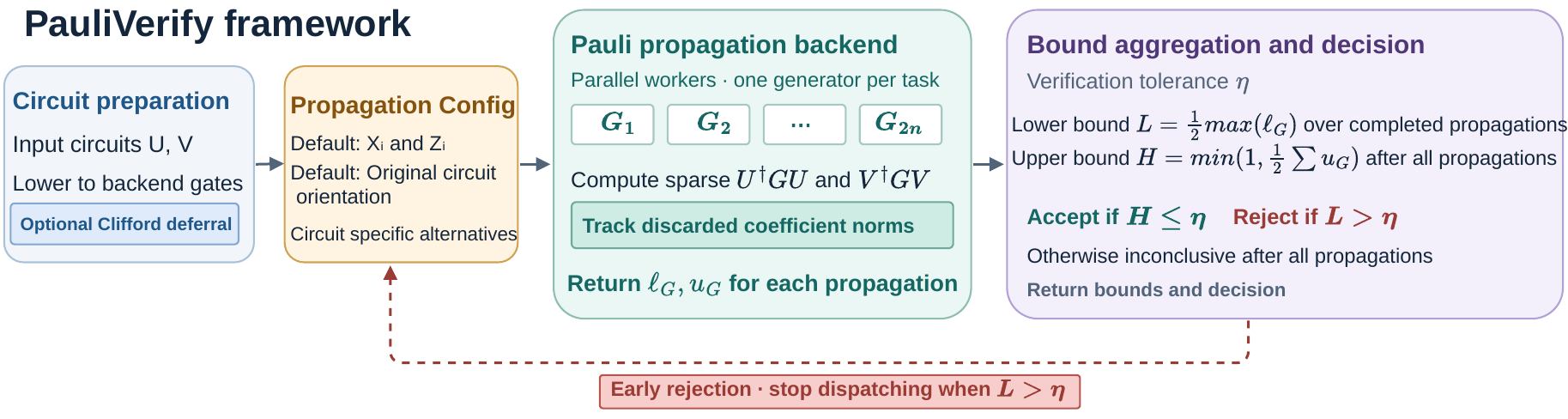}
    \caption{
        Overview of the PauliVerify framework.
    }
    \label{fig:framework}
\end{figure*}

\section{PauliVerify Framework}
\label{sec:framework}

Building on the process-infidelity bounds established in Section~\ref{sec:pf-error-bounds}, we now describe the PauliVerify framework. Figure~\ref{fig:framework} illustrates the overall design.

\subsection{Overview}
\label{sec:framework_overview}

PauliVerify takes two $n$-qubit unitary circuits $U$ and $V$
and a process-infidelity tolerance $\eta$ as input.
It computes an interval containing $\mathcal I(U,V)$
and returns one of three outcomes: equivalent within
the specified tolerance, not equivalent within that
tolerance, or inconclusive.
The tolerance $\eta$ determines the acceptable circuit
error, while a separate truncation threshold controls
the cost of Pauli propagation.

As illustrated in Fig.~\ref{fig:framework}, PauliVerify consists of four components: circuit preprocessing, propagation configuration specifying the generator set and circuit orientation, a Pauli propagation backend, and error-bound aggregation with tolerance-based decision making.

PauliVerify supports a modular propagation interface designed to integrate existing packages, such as
Qiskit pauli-prop~\cite{pauli-prop}, PauliPropagation.jl~\cite{rudolph_2026_pauli}, and cuQuantum~\cite{bayraktar_2023_cuquantum}.
To account for truncation errors, the backend must expose information about discarded coefficients, which may require additional instrumentation. Our implementation uses PauliPropagation.jl, augmented with a tracker that accumulates the norms of discarded coefficients during propagation.

The aggregation component combines generator mismatch intervals using Eq.~\eqref{eq:pf-truncated-interval}. Since each generator provides an independent lower bound, PauliVerify can reject equivalence as soon as $\ell_G/2>\eta$, without evaluating the remaining generators. Otherwise, it combines the generator bounds to determine whether equivalence can be certified or the result is inconclusive.

The following subsections discuss three optimizations: Clifford deferral to reduce propagation cost, generator selection to balance cost and bound tightness, and generator scheduling to enable early rejection and parallel execution.

\subsection{Clifford Deferral}
\label{sec:clifford_deferral}

We employ Clifford deferral to reduce the cost of Pauli propagation by moving Clifford gates toward the end of a circuit. Clifford deferral exploits the fact that a Clifford operator $C$ can be commuted through a Pauli product rotation $R_P(\theta)=e^{-i\theta P/2}$:
\begin{equation}
    C R_P(\theta)=R_{P'}(\theta)C,
    \quad P'=CPC^\dagger.
    \label{eq:clifford_commutation}
\end{equation}
This transformation preserves circuit functionality while changing the rotation axes. Similar techniques have been explored in quantum circuit compilation~\cite{litinski2019magic,de2024faster,
liu2025quclear}.

\begin{figure}[t]
    \centering
    \includegraphics[width=\linewidth]{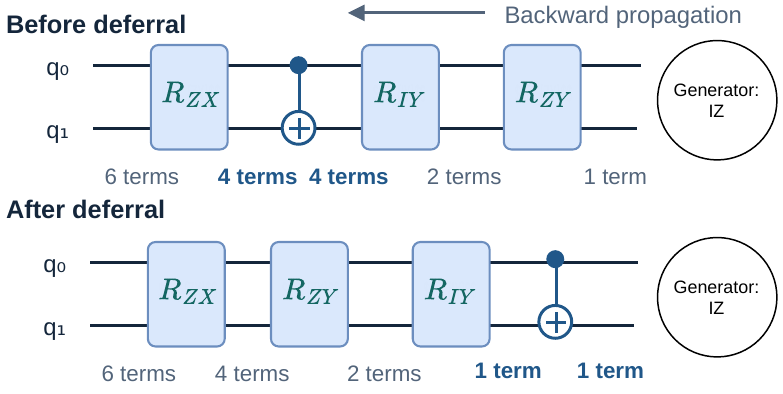}
    \caption{Clifford deferral reduces intermediate Pauli propagation costs by moving Clifford gates before Pauli-term expansion during backward propagation.}
    \label{fig:clifford_deferral}
\end{figure}

Figure~\ref{fig:clifford_deferral} illustrates this optimization. In the original circuit, backward propagation of $IZ$ produces two terms after $R_{ZY}$ and four terms after $R_{IY}$. The CNOT must then conjugate all four terms. After deferral, the CNOT is encountered first and acts on only one term, while the number of terms processed by the non-Clifford rotations remains unchanged.

The main overhead of deferral comes from preprocessing, which updates the rotation axes as Clifford gates are moved through Pauli rotations. However, Pauli-term counts can grow rapidly during propagation, potentially exponentially with the number of non-Clifford rotations, making it beneficial to apply Clifford gates before such expansion. Moreover, preprocessing is performed only once, and the transformed circuit is reused across all $2n$ generator propagations. We evaluate the resulting performance benefits in Section~\ref{subsec:rq3_scalability}.

\subsection{Pauli Generators and Propagation Direction}
\label{sec:generator_selection}

The standard generators $\{X_i,Z_i\}_{i=1}^{n}$ are sufficient but not unique.
The process-infidelity bound holds for any complete set of $2n$ independent
Pauli generators, since every nonidentity Pauli anticommutes with at least one
generator. Alternatives include choosing two distinct axes from
$\{X_i,Y_i,Z_i\}$ on each qubit or applying a common Clifford conjugation to
the standard set. 

Propagation direction provides another degree of freedom. Replacing both
circuits $U$ and $V$ by their adjoints preserves their process infidelity, since $|\operatorname{Tr}(UV^\dagger)|=|\operatorname{Tr}(U^\dagger V)|$.
However, generator choice and direction can change commutation, branching,
and cancellation during propagation. They can also change the individual
mismatches and accumulated truncation errors, affecting the reported bound
without changing the true circuit infidelity.

We explored static commutation heuristics and probe-based selection strategies to identify lower-cost configurations. The static commutation scores are inexpensive but do not capture the evolving Pauli expansion and subsequent cancellations. In contrast, probe-based strategies estimate propagation costs by evaluating a small subset of generators before full verification. For generator selection, we evaluated different Pauli axis pairs on a subset of qubits and applied the lowest-cost configuration to the remaining qubits. For direction selection, we compared full-depth propagation on a small subset of generators in both directions and selected the cheaper direction.

Our results show that alternative configurations can improve performance on individual circuits, but the benefits are inconsistent. For example, selecting $XY$ generators achieves a $1.14\times$ speedup over the standard $XZ$ generators on an 8-qubit Qiskit RealAmplitudes ansatz. Similarly, reversing the propagation direction achieves a $1.48\times$ speedup on QAOA-8, but the improvement decreases to $1.07\times$ when including two-qubit probing overhead. On Ising-8, direction probing selects the cheaper original direction but reduces overall performance to $0.78\times$ of the baseline, due to the probing overhead. These results indicate that the cost of identifying a favorable configuration can outweigh the resulting propagation savings.

\emph{Design decision.}
Although alternative generators and propagation directions offer opportunities for instance-specific optimization, our experiments do not identify a selection strategy that consistently improves end-to-end verification time. We therefore use the standard $XZ$ generators and original circuit direction by default, avoiding additional selection overhead.
PauliVerify retains support for alternative
configurations, which can be selected when
circuit-specific information or prior profiling indicates a benefit.

\subsection{Early Rejection}
\label{sec:early_rejection}

The lower process-infidelity bound permits rejection
before all generators are evaluated. For a set
$\mathcal S$ of completed generator comparisons,
\begin{equation}
    L_{\mathcal S}
    =\frac12\max_{G\in\mathcal S}\ell_G
    \le \mathcal I(U,V).
\end{equation}
The checker therefore rejects as soon as
$L_{\mathcal S}>\eta$. This decision remains valid
regardless of the unevaluated generators. Backends return completed mismatch intervals incrementally
to the shared aggregation layer. Upon rejection, the framework stops issuing generators and cancels outstanding work where supported.
If early rejection does not occur, the checker evaluates the complete generator set and accepts when $\min\{1,\frac12\sum_G u_G\}\le\eta$. An upper bound exceeding $\eta$ alone is inconclusive.

Early rejection is particularly beneficial for
AI-driven circuit optimization, where proposed
transformations may introduce substantial errors.
By terminating verification once inequivalence is
established, PauliVerify avoids unnecessary
propagation work. We evaluate its benefits in
Section~\ref{sec:ai-adder}.

\subsection{Parallel Execution.}
\label{ssec:parallel_execution}
Most of PauliVerify's computational workload is inherently parallelizable, as its dominant cost comes from the $2n$ independent Pauli-generator comparisons, which can be executed concurrently. Each worker propagates one generator through both circuits, tracks its truncation errors, and returns a mismatch interval $[\ell_G,u_G]$. Circuit preprocessing is performed once per circuit, and the prepared representations are reused across propagations. Aggregation requires only a maximum over the lower endpoints and a sum over the upper endpoints, introducing little coordination overhead.

    \section{Evaluation}
\label{sec:evaluation}
\subsection{Experiment Setup}
\label{subsec:exp_setup}
\paragraph{Implementation} We implemented PauliVerify in Julia using the open-source \verb|PauliPropagation.jl| version 0.7.3 as the Pauli propagation backend~\cite{rudolph_2026_pauli}.
While many Pauli propagation software packages exist, we chose this backend for its speed, extensibility, and its availability at the start of experimentation. The default truncation threshold is $10^{-10}$. Unless otherwise specified, all experiments use a single CPU thread to ensure a consistent comparison. We use the default $XZ$ generators and forward circuit orientation. We ran the experiments on a MacBook Pro running macOS 26.7.3 with
an Apple M4 Max (12 performance cores and 4 efficiency cores), 128~GB of unified memory, and a 1~TB SSD. All benchmarks ran on the CPU.

\paragraph{Baselines} We evaluate PauliVerify's accuracy and scalability against two exact and two approximate QCEC tools. The two exact checkers come the Munich Quantum Toolkit's (MQT) \verb|mqt-qcec| 3.5.0 package~\cite{burgholzer_2021_qcec}, and use decision diagrams and ZX-calculus methods; we denote these by \emph{MQT DD} and \emph{MQT ZX}, respectively.
The two approximate checkers compute process infidelity $\mathcal I(U,V)$ through naive matrix construction, one using Qiskit as a backend and the other using BQSKit~\cite{younis_2021_bqskit} version 1.2.1 with bqskit-ft 0.2.0 for fault tolerant synthesis.

\paragraph{Benchmark} Our circuit benchmark suite consists of 28 algorithms from the MQT benchmark package, \verb|mqt-bench|~\cite{quetschlich_2023_mqt}, along with 3 custom circuit families for 1D Ising, 2D Ising, and 1D Fermi-Hubbard model simulation~\cite{gharibyan_2025_practical}.
From \verb|mqt-bench|'s 35 available algorithms, we obtained 28 by excluding (1) algorithms with no circuit in the 8-10 qubit range and (2) algorithms requiring dynamic feed-forward.
For example, condition (1) excluded Shor's algorithm and condition (2) excluded the dynamic QFT.
We limit circuits to the 8-10 qubit range to keep runtimes under 2 hours; larger circuits frequently exceeded this timeout threshold.
This left us with a nearly-comprehensive set of 28 feasible algorithms from \verb|mqt-bench|.
Since many of these algorithms are computational primitives, we additionally included full-application algorithms for 3 many-body physics simulations. The choice of these applications is motivated by Pauli propagation's prior success in simulating circuits of these types~\cite{gharibyan_2025_practical}.

\paragraph{Approximately equivalent circuit pairs}
For each benchmark, we use the logical circuit in the $\{CX,U_3\}$ basis as the reference and generate a Clifford+$T$ candidate from a Qiskit optimization-level-3 version of the same circuit. We synthesize the candidate using the default BQSKit-FT~\cite{bqskit_ft} Clifford+$T$ workflow at optimization level~1 with \texttt{synthesis\_epsilon} set to $10^{-6}$. The synthesis setting controls rotation gate synthesis approximations during compilation. 

Our experiments address the following research questions: 
\begin{rqs}
    \item What threshold \( \eta \) best separates approximately equal and truly unequal circuits, and how does PauliVerify's accuracy compare to existing checkers?
    \item How does the truncation error threshold in Pauli propagation affect PauliVerify's runtime and accuracy?
    \item How does PauliVerify's runtime scalability compare to existing checkers? And how do Clifford deferral and parallelism affect the scalability?
\end{rqs}
Finally, we present two case studies demonstrating
PauliVerify's practical utility in verification-guided
FTQC synthesis optimization and verification of
LLM-proposed circuit optimizations.

\begin{table}[t]
    \centering
    \caption{Circuit suite for RQ1, 2 and 3.}
    \label{tab:rq12-benchmarks}
    \footnotesize
    \begin{tabular*}{\columnwidth}{@{\extracolsep{\fill}}lrlr@{}}
        \toprule
        Benchmark & Qubits & Benchmark & Qubits \\
        \midrule
        AE & 8 & Entangled QFT & 8 \\
        BMW cardinality & 8 & QNN & 8 \\
        BMW copula & 8 & Exact QPE & 8 \\
        BV & 8 & Inexact QPE & 8 \\
        CDKM ripple adder & 8 & Quantum walk & 8 \\
        Deutsch--Jozsa & 8 & Random circuit & 8 \\
        Draper QFT adder & 8 & RG QFT multiplier & 8 \\
        Full adder & 8 & VQE real amplitudes & 8 \\
        GHZ & 8 & VQE SU(2) & 8 \\
        Graph state & 8 & VQE two-local & 8 \\
        Grover & 8 & W state & 8 \\
        Fermi--Hubbard 1D & 8 & Half adder & 9 \\
        Ising 1D & 8 & HRS multiplier & 9 \\
        Modular adder & 8 & Ising 2D & 9 \\
        QAOA & 8 & VBE ripple adder & 10 \\
        QFT & 8 & & \\
        \bottomrule
    \end{tabular*}
\end{table}

\subsection{RQ1: Equivalence Threshold for Distinguishing Approximately Equal and Truly Unequal Circuits}
\label{subsec:RQ1}
In this experiment, we investigate whether a suitable process-infidelity threshold $\eta$ can distinguish approximately equivalent circuits from those containing compiler errors. We evaluate 248 circuit pairs derived from the 31 benchmarks in Table~\ref{tab:rq12-benchmarks}. Approximately equivalent pairs are generated using BQSKit-FT, as described in Section~\ref{subsec:exp_setup}, with per-rotation synthesis tolerances of $10^{-6}$, $10^{-8}$, and $10^{-10}$.

\begin{figure}[h!]
    \includegraphics[width=\linewidth]{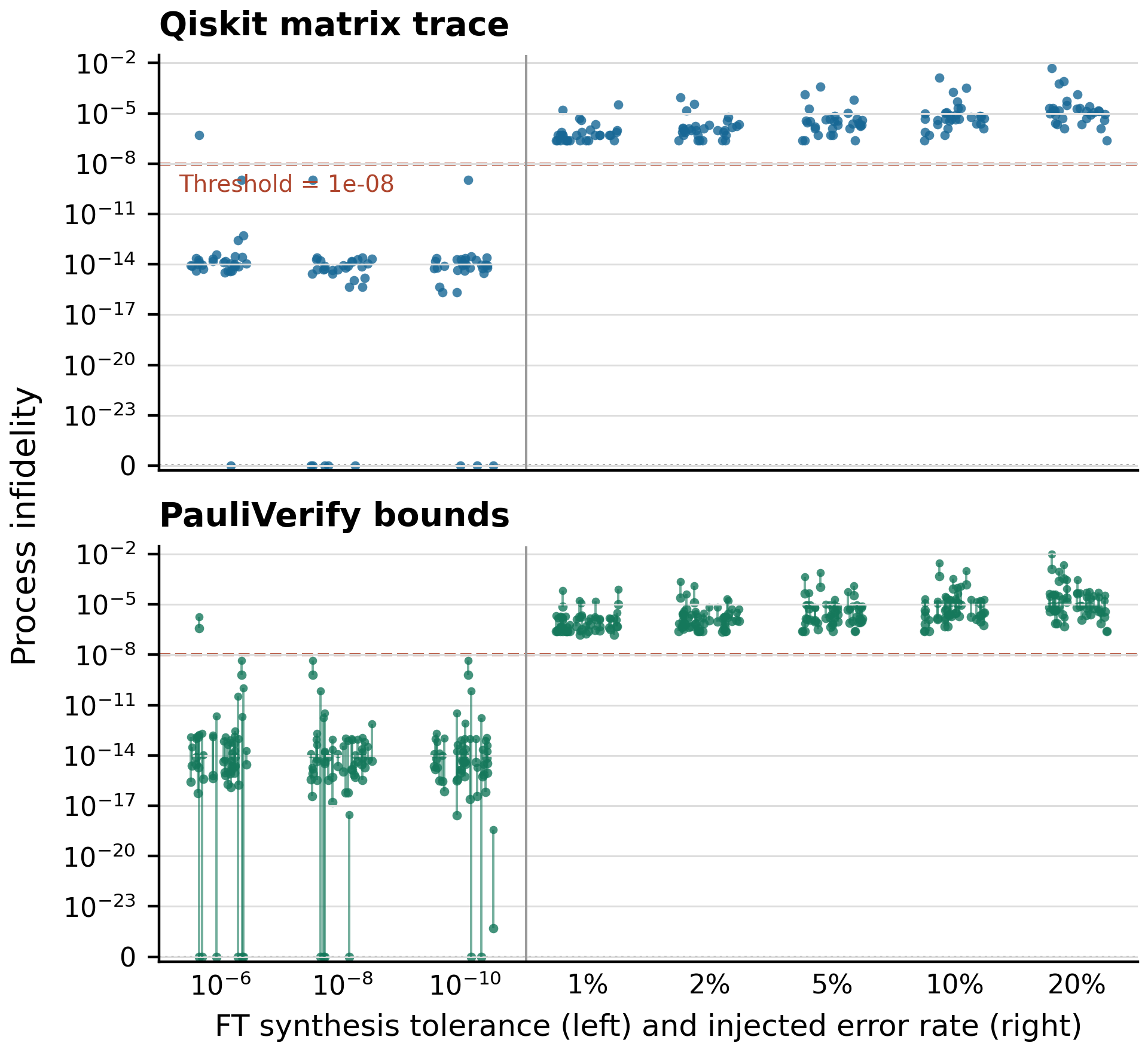}
    \caption{
        Errors in 31 quantum circuit pairs using different fault tolerant synthesis threshold and different rates of compiler bugs. For PauliVerify we show the two dots per circuit pair representing the lower and the upperbound on infidelity.
    }
    \label{fig:threshold}
\end{figure}

To construct faulty circuit pairs, we introduce errors into optimized $\{CX,U3\}$ circuits by perturbing randomly selected $U3$ gate parameters. We consider five perturbation rates: 1\%, 2\%, 5\%, 10\%, and 20\%, and compare each modified circuit against its original $\{CX,U3\}$ circuit. For all pairs, we compute the process infidelity $\mathcal I(U,V)$ using the exact unitary matrix trace obtained with Qiskit. Figure~\ref{fig:threshold} compares the resulting infidelity distributions to assess whether a threshold can separate synthesis approximation errors from injected compiler errors.

The strip plots indicate a fairly clear upper bound of \( \eta = 10^{-8} \) that separates process infidelity from approximation and residuals from true compiler bugs.
All but one process infidelity from the Clifford+$T$ synthesized circuit pairs is lower than \( 10^{-8} \), while 100\% of process infidelities from the injected compiler error pairs are greater than \( 10^{-8} \). The sole outlier occurs at a per-rotation synthesis tolerance of $10^{-6}$, where accumulated synthesis errors exceed the threshold. For PauliVerify, each circuit pair is represented
by two points corresponding to the lower and upper
bounds on process infidelity. The exact
process infidelity computed using Qiskit's matrix-trace method serves as ground truth. All exact values lie within PauliVerify's certified intervals, and the two methods exhibit closely matching infidelity distributions.

Interestingly, the computed lower bound $L_S \leq \mathcal{I}(U, V)$ on true compiler error process infidelity remains tight even as the compiler error rate increases from 1\% to 20\%.
Pairs with true compiler bugs near the threshold likely arise from algorithms with few parameters in \( \{CX, U3\} \) form, such as the GHZ state preparation.
In these cases, the same number of $U3$ parameters may be changed for each error rate because (1) we force at least one $U3$ parameter to change and (2) one $U3$ parameter may be less than 20\% of the circuit's $U3$ parameter count.

In contrast, the median process infidelity increases with compiler error rate as expected, from \( I \approx 5.00\times10^{-7} \) at 1\% error rate to \( I \approx 1.34\times10^{-5} \) at 20\% error rate. This trend suggests that PauliVerify's error bounds could help quantify the severity of compiler errors and distinguish minor deviations from substantial circuit errors. We leave a systematic investigation of this capability for future work.

\begin{figure}[h!]
    \includegraphics[width=\linewidth]{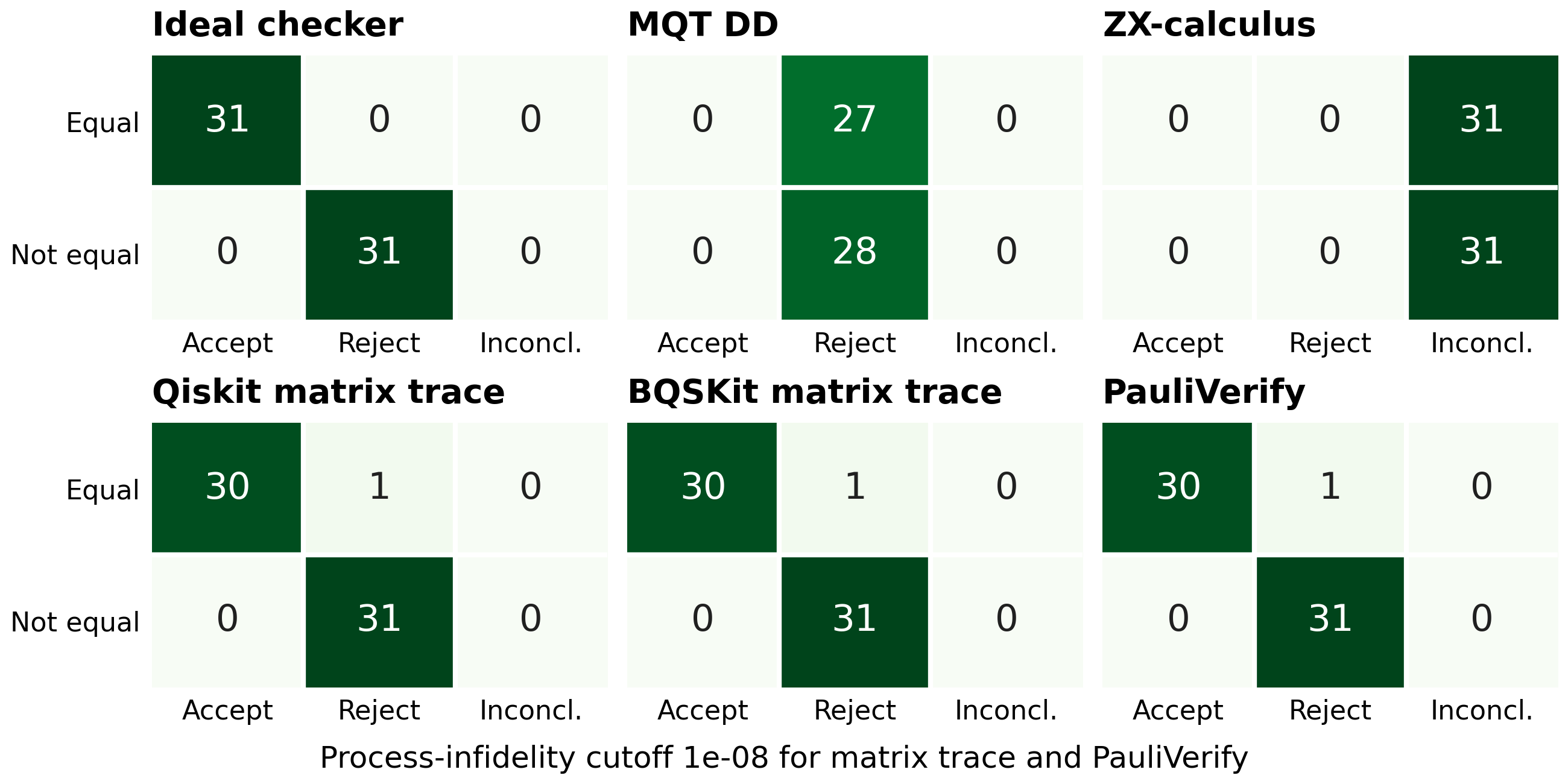}
    \caption{
        Confusion matrices for equivalence checkers on 62 quantum circuit pairs: half equal and half not.
    }
    \label{fig:accuracy}
\end{figure}

The threshold \( \eta= 10^{-8} \) allows fair comparison of exact and approximate checkers by converting the latter's continuous output to a discrete equal/not equal/inconclusive decision. Explicitly, the matrix trace methods compute exact infidelity $I$ and return "equal" if \( I \leq \eta \) and "not equal" if \( I > \eta \).
Since PauliVerify computes an error bound $[L,H]$, it returns "equal" if \( H \leq \eta \), "not equal" if \( L > \eta\), and "inconclusive" otherwise.
\Cref{fig:accuracy} shows the results.

For the experimental results, we first examine the confusion matrices for MQT DD and MQT ZX. Both checkers produce the same outcomes for approximately equivalent and inequivalent circuit pairs, indicating their inability to distinguish acceptable approximation errors from genuine circuit mismatches. MQT DD completed only 55 circuit pairs, with seven additional pairs exceeding the two-hour timeout.

In contrast, the confusion matrices for Qiskit matrix trace, BQSKit matrix trace, and PauliVerify exhibit far more accurate correlations between the circuit pairs' equality and the checker output. They all returned the correct result for 61 of 62 pairs, nearly matching the performance of a perfect checker.

\subsection{RQ2: Truncation Error Tradeoff}

\begin{figure}[t]
    \centering
    \includegraphics[width=0.96\linewidth]{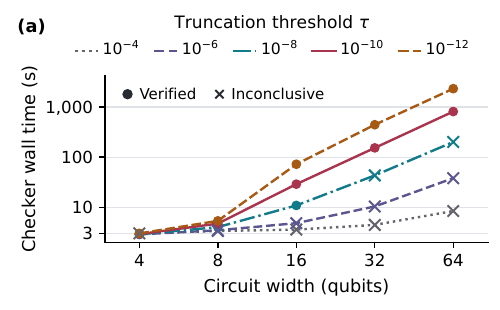}
    \par
    \vspace{-2mm}
    \includegraphics[width=0.96\linewidth]{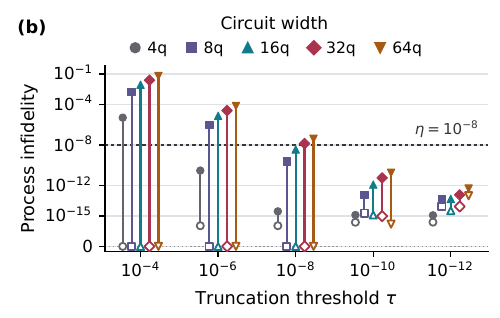}
    \caption{Checker wall time (a) and infidelity bounds (b)
    for the 1D Ising truncation sweep. Dots mark verification at
    $\eta=10^{-8}$, and crosses mark inconclusive checks. Open and
    filled markers in (b) show lower and upper bounds.}
    \label{fig:rq3-truncation}
\end{figure}

The truncation error in Pauli propagation packages will significantly affect the runtime and solution quality. To quantify this tradeoff, we sweep the Pauli propagation truncation threshold $\tau$ from $10^{-4}$ to $10^{-12}$ on five 1D Ising circuit pairs ranging from 4 to 64 qubits, with the process-infidelity acceptance threshold fixed at $\eta = 10^{-8}$.  \Cref{fig:rq3-truncation}(a) reports checker wall time and verification outcomes, and \cref{fig:rq3-truncation}(b) shows the corresponding truncation-corrected lower and upper bounds. As expected, decreasing $\tau$ tightens the error bounds but substantially increases runtime. The largest truncation threshold that successfully certifies all five circuit pairs is $\tau=10^{-10}$. Further reducing $\tau$ to $10^{-12}$ yields tighter bounds and higher runtime without changing the verification outcomes. We therefore use $\tau=10^{-10}$ for the remaining experiments.

\subsection{RQ3: Runtime Scalability Comparison}
\label{subsec:rq3_scalability}

Although Section~\ref{subsec:RQ1} shows matrix trace to be the most accurate method for QCEC of approximate circuits, the required unitary matrices scale exponentially in the number of qubits.
This experiment therefore shows the checkers' runtime versus qubit count for six selected algorithms from our 31-algorithm benchmark suite: Ising 1D, Ising 2D, Fermi-Hubbard 1D, QFT, graph state prep, and QAOA.
We choose the three many-body physics simulations because Pauli propagation has demonstrated prior success in simulating circuits of these types.
Additionally, we choose the graph state preparation circuit because it is Clifford, and can thus be efficiently checked using Pauli propagation.
Finally, we include QAOA and QFT as baselines for which all methods scale similarly poorly.

\begin{figure*}[t]
  \centering
  \includegraphics[width=\textwidth]{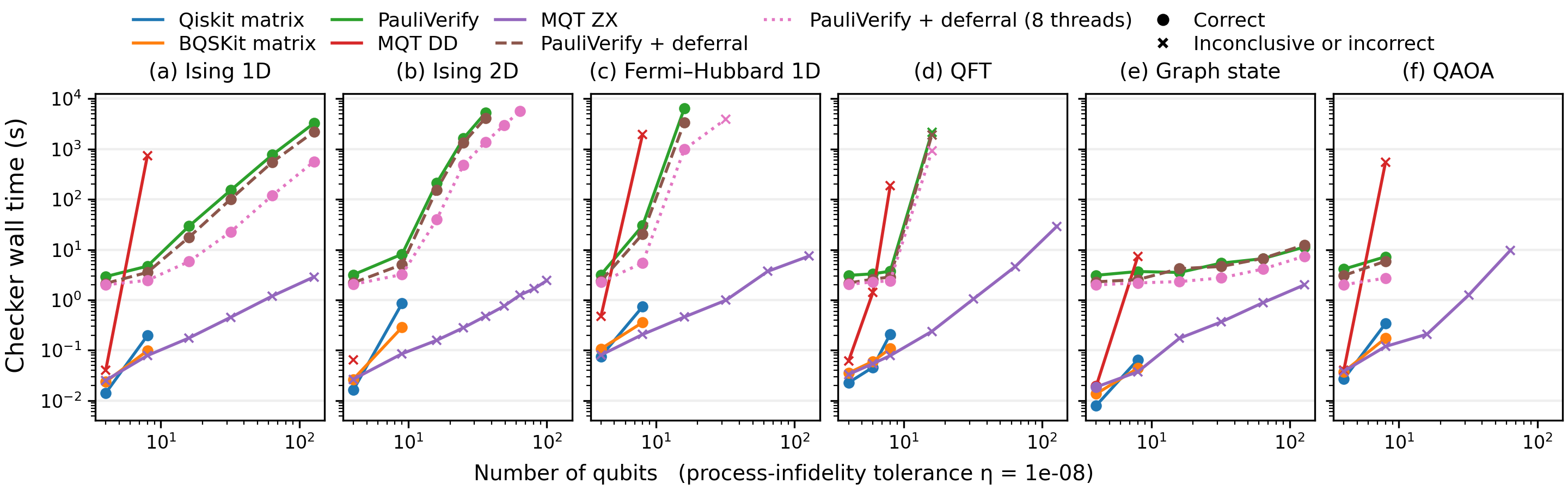}
  \caption{Verification runtime across six benchmark families.}
  \label{fig:runtiume}
\end{figure*}

For each of the six algorithms, we construct circuit pairs from 4--128 qubits, each one consisting of the original logical circuit and a Clifford+T circuit synthesized with per-rotation threshold \( \varepsilon = 10^{-6} \).
Accordingly, the circuit pairs in this experiment are all considered approximately equal.
Once a checker failed to complete for a pair of a given size, we did not run it on any larger circuit pairs for that same algorithm.
\Cref{fig:runtiume} displays the results.

In this figure, data points marked by a circle indicate that the given checker correctly returned "equal" for the given circuit pair, while data points marked by an X indicate the checker returned "not equal" or "inconclusive."
As in previous experiments, we set a timeout of 2 hours for each circuit pair.

The plots suggest that PauliVerify scales better than the other checkers for quantum many-body physics simulation and Clifford circuit verification, successfully verifying
all tested instances. In the case of Ising 1D, PauliVerify's largest correct result occurred at 128 qubits, while the next-largest correct result by another checker occurred at just 8 qubits --- a \( 16 \times \) increase. PauliVerify incurs approximately five seconds of Julia startup and compilation overhead, explaining the similar runtimes observed for small, four-qubit circuits. In Section~\ref{sec:ai-adder}, we report warm-start verification times that exclude this one-time overhead, with runtime dropping below one second.

Three of the equivalence checkers, MQT DD and both matrix trace checkers, failed to complete for any circuits with 10 or more qubits.
In the case of MQT DD, these attempts were killed because they exceeded the 2-hour timeout.
In contrast, the matrix trace checkers failed because they ran out of memory while storing the \( 2^n \times 2^n \) matrices.

MQT ZX completed for all tested circuit pairs. Moreover, its runtime was the lowest for nearly all pairs, and always less than 20 seconds. However, except for the 4-qubit graph state circuit pair, it always returned "inconclusive."
So although MQT ZX was fast, it almost never correctly verified the circuits.

The Fermi-Hubbard, QFT and QAOA posed a challenge for all checkers, due to their rapid growth of rotation gates with number of qubits. The methods quickly scaled beyond the 2h time limit.

Figure~\ref{fig:runtiume} also evaluates Clifford deferral and parallel execution. Clifford deferral reduces verifier wall time on 23 of 26 matched instances, with a mean per-instance reduction of 22.8\%. The exceptions are graph-state circuits at 16, 64, and 128 qubits: their Clifford structure leaves little branching cost to eliminate, so deferral overhead can outweigh the savings. Using eight threads improves all 26 instances, reducing runtime by a further 42.2\% relative to single-threaded deferral and by 55.1\% relative to the original single-threaded
method.

\subsection{Case Study: Verification-guided FTQC Synthesis Optimization}

Fault-tolerant quantum computing requires synthesizing
arbitrary rotations into Clifford+$T$ circuits.
A common conservative approach distributes a
circuit-wide synthesis error budget uniformly across
all rotations. For a circuit containing $R$ rotations,
each rotation is assigned a synthesis tolerance of
$\varepsilon_{\mathrm{synth}}/R$, where
$\varepsilon_{\mathrm{synth}}$ denotes the total
process-distance budget.

This allocation follows the triangle-inequality
(TI) bound used in prior approximate synthesis
methods~\cite{patel_2022_quest}.
Specifically, if $\epsilon_i$ bounds the process
distance $\sqrt{\mathcal I(G_i,\widetilde G_i)}$
between rotation $G_i$ and its synthesized
approximation $\widetilde G_i$, the circuit-wide
process infidelity satisfies
\begin{equation}
    \mathcal I(U,V)
    \leq \left(\sum_{i=1}^{R}\epsilon_i\right)^2.
    \label{eq:triangle_synthesis_bound}
\end{equation}
We refer to this as the \emph{triangle-inequality
(TI) bound}. However, this worst-case bound can
be overly conservative, requiring unnecessarily
accurate rotations and increasing the $T$-gate cost.
We investigate whether tighter circuit-level error bounds enable more efficient synthesis through nonuniform error allocation. Our results show that PauliVerify produces error bounds several orders of magnitude tighter than the triangle-inequality (TI) bound.

We sweep uniform and nonuniform per-rotation
Clifford+$T$ synthesis tolerances for 1D Ising
circuits with 4--64 qubits, under a fixed
process-infidelity budget of $\eta=10^{-8}$.
We compare PauliVerify against the TI bound
and matrix-trace-based verification. For 4- and
8-qubit circuits, the matrix method computes the
exact process infidelity. For larger circuits,
where full-matrix computation becomes impractical,
we partition the synthesis into blocks involving
at most 8 qubits and combine their matrix-based
error bounds using the triangle inequality.
Table~\ref{tab:ising-synthesis-sweep} reports
the minimum $T$-count among candidates certified
by each method.

PauliVerify identifies the same minimum-$T$ candidates as full-matrix verification for 4- and 8-qubit circuits. For 16-, 32-, and 64-qubit circuits, PauliVerify certifies candidates with 48, 1,680, and 4,176 fewer $T$ gates, respectively, than the best candidates certified by the partitioned matrix method. For the 64-qubit circuit, the best PauliVerify
candidate uses $R_X$ synthesis tolerances of
$4\times10^{-6}$ on even-indexed qubits and
$3\times10^{-6}$ on the remaining qubits, with
$3\times10^{-6}$ for all $R_Z$ rotations.
The TI bound estimates a process infidelity of
$4.80\times10^{-6}$, while the partitioned
matrix method gives $8.65\times10^{-8}$.
Both exceed the target tolerance.
In contrast, PauliVerify certifies an upper bound
of $8.98\times10^{-9}$, satisfying the error
budget. This candidate reduces the $T$-count by
10.1\% compared with the best candidate certified
by the partitioned matrix method and by 20.9\%
compared with the uniform-tolerance baseline.

These results demonstrate that tighter
circuit-level error certification can enable
more aggressive synthesis approximations and
reduce the $T$-gate cost while satisfying the
specified error budget.

\begin{table}[t]
    \centering
    \scriptsize
    \setlength{\tabcolsep}{2.5pt}
    \caption{Minimum certified $T$-count under a
    circuit-wide infidelity tolerance of
    $\eta=10^{-8}$. Matrix verification uses full
    matrices for 4--8 qubits and partitioned
    matrices for larger circuits.
    $B_{\mathrm{TI}}$ and $B_{\mathrm{PV}}$ are
    the TI and PauliVerify upper bounds. 
    }
    \label{tab:ising-synthesis-sweep}

    \resizebox{\columnwidth}{!}{%
    \begin{tabular}{@{}rrrrccrr@{}}
        \toprule
        Qubits
        & \shortstack{TI\\$T$-count}
        & \shortstack{Matrix\\$T$-count}
        & \shortstack{PauliVerify\\$T$-count}
        & $B_{\mathrm{TI}}$
        & $B_{\mathrm{PV}}$
        & \shortstack{Savings\\vs. Matrix}
        & \shortstack{Savings\\vs. TI} \\
        \midrule
         4 &  2{,}064 &  1{,}824 &  1{,}824
           & $1.30\times10^{-7}$ & $2.50\times10^{-9}$
           & 0.0\% & 11.6\% \\
         8 &  4{,}872 &  3{,}960 &  3{,}960
           & $6.08\times10^{-7}$ & $5.12\times10^{-9}$
           & 0.0\% & 18.7\% \\
        16 & 10{,}824 &  8{,}808 &  8{,}760
           & $1.05\times10^{-6}$ & $9.63\times10^{-9}$
           & 0.5\% & 19.1\% \\
        32 & 22{,}440 & 19{,}464 & 17{,}784
           & $3.13\times10^{-6}$ & $7.85\times10^{-9}$
           & 8.6\% & 20.7\% \\
        64 & 47{,}184 & 41{,}496 & 37{,}320
           & $4.80\times10^{-6}$ & $8.98\times10^{-9}$
           & 10.1\% & 20.9\% \\
        \bottomrule
    \end{tabular}}

\end{table}

\subsection{Case Study: Verifying AI proposed Circuit Optimizations}
\label{sec:ai-adder}
AI optimization workflows, including evolutionary search, propose many candidate designs and therefore benefit from fast verification. Quantum addition is an important subroutine in FTQC. We asked an AI assistant (GPT-6 Astra) to reduce the $T$-count of VBE ripple-carry adders. It proposed two transformations using established relative-phase Toffoli techniques~\cite{maslov2016advantages}. \emph{Paired replacement (P)} substitutes repeated Toffolis on the same wires with a relative-phase Toffoli and its inverse, attempting to cancel their added phases. The more aggressive \emph{replace all (All)} additionally substitutes unpaired Toffolis. This arithmetic example is also amenable to specialized checkers such as kickmix~\cite{khattar2026leveraging}. We focus here on comparison with general-purpose equivalence checkers to evaluate their effectiveness in validating AI-proposed optimizations.~\cite{khattar2026leveraging}.

The experimental results are listed in Table~\ref{tab:vbe-warm}. On 13-, 19-, and 25-qubit adders, paired replacement reduced $T$-count by 46.7\%, 49.3\%, and 50.5\%, respectively. PauliVerify accepted these candidates, and DD confirmed exact equivalence. Replacing all Toffolis saved six additional $T$ gates but was rejected by both methods. ZX returned the inconclusive verdict \texttt{probably\_not\_equivalent} for all six candidates, failing to distinguish valid optimizations from incorrect transformations.

Starting a fresh worker for each check added roughly 4--5~s
of initialization and setup for PauliVerify and 1--2~s for DD
and ZX. To reflect repeated candidate validation in an AI
optimization loop, we kept Python running for all methods
and reused Julia workers for PauliVerify. Table~\ref{tab:vbe-warm} shows that early rejection accelerates invalid-candidate validation by $1.63\times$, $3.13\times$, and $5.45\times$, respectively, by checking only one generator. Accepted candidates require all $2n$ generators. DD is faster on the smaller valid rewrites, while at 25 qubits PauliVerify with early rejection is $11.3\times$ faster on the valid candidate and $392\times$ faster on the invalid one. ZX terminates sooner but does not conclusively resolve these pairs.

\begin{table}[t]
  \centering
  \footnotesize
  \setlength{\tabcolsep}{0pt}
  \renewcommand{\arraystretch}{1.12}
  \caption{Warm-start VBE adder verification. Times are median
  request latencies in seconds after one warm-up pass.
  PV and PV-E denote PauliVerify without and with early
  rejection. A/R/I denote acceptance/rejection/inconclusive.
  P denotes paired replacement; All replaces every Toffoli.}
  \label{tab:vbe-warm}
  \begin{tabular*}{\columnwidth}
    {@{\extracolsep{\fill}}rlrrrrr@{}}
    \toprule
    $n$ & Edit & $T$ count & PV & PV-E & DD & ZX \\
    \midrule
    13 & P   & $90\to48$
       & .034 A & .034 A & .011 A & .008 I \\
       & All & $90\to42$
       & .031 R & .019 R & .028 R & .008 I \\
    19 & P   & $142\to72$
       & .125 A & .121 A & .101 A & .012 I \\
       & All & $142\to66$
       & .108 R & .034 R & .593 R & .011 I \\
    25 & P   & $194\to96$
       & .555 A & .549 A & 6.206 A & .016 I \\
       & All & $194\to90$
       & .483 R & .089 R & 34.751 R & .015 I \\
    \bottomrule
  \end{tabular*}
\end{table}

    \section{Conclusion}
\label{sec:conclusion}
We have presented PauliVerify, a framework for checking the functional equivalence of two approximately equal quantum circuits.
Our framework is more accurate for this task than existing QCEC tools based on exact circuit equivalence, and more scalable for certain classes of quantum circuits such as many-body physics and Clifford circuits.
The framework's primary innovation is to avoid the direct construction of large unitary matrices, instead using Pauli propagation to construct them indirectly as coordinate vectors in the Pauli basis.

    \section*{Acknowledgements}
        We are grateful to Xiang Fang for providing the code for Fermi-Hubbard benchmark circuit generation.
        This research used Argo, Argonne National Laboratory’s internal generative AI interface relying on GPT-6 Astra to generate mathematical proofs and assist with manuscript drafting, plotting code, and LaTeX tables. The authors manually verified all proofs, and reviewed the text, figures, and tables.

        This material is based upon work supported by the DOE-SC Office of Advanced Scientific Computing Research MACH-Q project under contract number DE-AC02-06CH11357. 
    
    \printbibliography

    \appendices
    
    \section{Additional Proof Details}
\label{app:pf-pauli-identities}

We provide the detailed derivations of
Eqs.~\eqref{eq:pf-commutator-mismatch}
and~\eqref{eq:generator_anticommutation}.

\paragraph{Generator mismatch and Frobenius norm.}
Let $A=U^\dagger G U$ and $B=V^\dagger G V$.
Since $G$ is a Pauli operator, both $A$ and $B$
are Hermitian unitaries satisfying
$A^\dagger=A$, $B^\dagger=B$, and
$A^2=B^2=I$.

By the definition of the Frobenius norm,
\begin{equation}
\begin{aligned}
    \|A-B\|_F^2
    &=\operatorname{Tr}[(A-B)^\dagger(A-B)]\\
    &=\operatorname{Tr}(A^2+B^2-AB-BA)\\
    &=2d-2\operatorname{Tr}(AB)\\
    &=2d\epsilon_G,
\end{aligned}
\end{equation}
where we use the cyclic property of the trace
and the definition of $\epsilon_G$ in
Eq.~\eqref{eq:pf-generator-mismatch}.

The Frobenius norm is invariant under unitary
multiplication, i.e.,
$\|M\|_F=\|QMR\|_F$
for unitary matrices $Q$ and $R$.
Letting $W=UV^\dagger$, we have
\begin{equation}
\begin{aligned}
    \|A-B\|_F
    &=\|U(A-B)V^\dagger\|_F\\
    &=\|GUV^\dagger-UV^\dagger G\|_F\\
    &=\|GW-WG\|_F\\
    &=\|[G,W]\|_F.
\end{aligned}
\end{equation}
Combining these identities gives
Eq.~\eqref{eq:pf-commutator-mismatch}.

\paragraph{Generator mismatch and Pauli coefficients.}
Recall the Pauli expansion
$W=\sum_{P\in\mathcal P_n}\alpha_P P$.
By linearity of the commutator,
\begin{equation}
    [G,W]
    =\sum_{P\in\mathcal P_n}\alpha_P[G,P].
\end{equation}

Any two Pauli strings either commute or
anticommute. Therefore,
\begin{equation}
    [G,P]=
    \begin{cases}
        0, & GP=PG,\\
        2GP, & GP=-PG.
    \end{cases}
\end{equation}
Substituting this relation gives
\begin{equation}
    [G,W]
    =2\sum_{\substack{P\in\mathcal P_n\\GP=-PG}}
    \alpha_P GP.
\end{equation}

Since $G$ is unitary, multiplication by $G$
preserves Pauli orthogonality:
\begin{equation}
    \operatorname{Tr}[(GP)^\dagger(GQ)]
    =\operatorname{Tr}(P^\dagger Q)
    =d\delta_{PQ}.
\end{equation}
where $\delta_{PQ}$ is the Kronecker delta,
equal to $1$ if $P=Q$ and $0$ otherwise.

Consequently, all cross terms vanish when
computing the squared Frobenius norm:
\begin{equation}
\begin{aligned}
    \|[G,W]\|_F^2
    &=4\sum_{\substack{P,Q\\
        GP=-PG,\;GQ=-QG}}
        \alpha_P^*\alpha_Q
        \operatorname{Tr}[(GP)^\dagger(GQ)]\\
    &=4d\sum_{\substack{P\in\mathcal P_n\\GP=-PG}}
        |\alpha_P|^2.
\end{aligned}
\end{equation}

Finally, using
Eq.~\eqref{eq:pf-commutator-mismatch},
we obtain
\begin{equation}
    \frac{\epsilon_G}{2}
    =\frac{1}{4d}\|[G,W]\|_F^2
    =\sum_{\substack{P\in\mathcal P_n\\GP=-PG}}
    |\alpha_P|^2,
\end{equation}
which proves Eq.~\eqref{eq:generator_anticommutation}.

\end{document}